\documentclass[%
 aip,
apl,
 amsmath,amssymb,
preprint,%
]{revtex4-1}

\usepackage{graphicx}
\usepackage{dcolumn}
\usepackage{bm}
\usepackage{xcolor}
\usepackage[utf8]{inputenc}
\usepackage[T1]{fontenc}
\usepackage{mathptmx}
\usepackage{etoolbox}
\usepackage{miller}
\usepackage{chemformula}

\makeatletter
\def\@email#1#2{%
 \endgroup
 \patchcmd{\titleblock@produce}
  {\frontmatter@RRAPformat}
  {\frontmatter@RRAPformat{\produce@RRAP{*#1\href{mailto:#2}{#2}}}\frontmatter@RRAPformat}
  {}{}
}%
\makeatother
\begin{document}

\preprint{AIP/123-QED}

\title[SiC Moirés]{Unraveling hidden structures in embedded nanoparticle Moiré patterns using multislice electron ptychography}

\author{Aaditya Bhat}
\affiliation{Department of Materials Science and Engineering, Massachusetts Institute of Technology, Cambridge, MA, 02139 United States}

\author{Junghwa Kim}
\affiliation{Department of Materials Science and Engineering, Massachusetts Institute of Technology, Cambridge, MA, 02139 United States}

\author{Yeghishe Tsaturyan}
\affiliation{Pritzker School of Molecular Engineering, University of Chicago, Chicago, Illinois 60637, USA}

\author{Nazar Delegan}
\affiliation{Pritzker School of Molecular Engineering, University of Chicago, Chicago, Illinois 60637, USA}
\affiliation{Materials Science Division and Center for Molecular Engineering, Argonne National Laboratory, Lemont, Illinois 60439, USA}
\affiliation{Q-NEXT, Argonne National Laboratory, Lemont, Illinois 60439, USA}

\author{Bonnie Lin}
\affiliation{Department of Materials Science and Engineering, Massachusetts Institute of Technology, Cambridge, MA, 02139 United States}

\author{David D. Awschalom}
\affiliation{Pritzker School of Molecular Engineering, University of Chicago, Chicago, Illinois 60637, USA}
\affiliation{Materials Science Division and Center for Molecular Engineering, Argonne National Laboratory, Lemont, Illinois 60439, USA}
\affiliation{Q-NEXT, Argonne National Laboratory, Lemont, Illinois 60439, USA}
\affiliation{Department of Physics, University of Chicago, Chicago, Illinois 60637, USA}

\author{James M.~LeBeau}
\email{lebeau@mit.edu}
\affiliation{Department of Materials Science and Engineering, Massachusetts Institute of Technology, Cambridge, MA, 02139 United States}

\date{\today}

\begin{abstract}

Embedding nanoparticles in crystalline films offers the opportunity to engineer new material properties into well-established platforms. However, understanding the defects within and around these particles is required to predict behavior and guide fabrication. A particularly compelling material platform is silicon-on-insulator (SOI) with embedded silicon carbide (SiC) nanoparticles, where the latter hosts single-photon emitters and optically addressable spin qubits relevant for quantum technologies. Such a material platform can serve as a model system in which the atomic structure of particles, interfaces, and defects shape the quantum landscape. Here, we investigate the SiC-SOI composite via aberration-corrected scanning transmission electron microscopy (STEM) and multislice electron ptychography (MEP). In conventional transmission electron microscopy, Moiré patterns arise from overlapping, mismatched SiC and silicon structures, obscuring the underlying crystal structure, defects, and distortions. To overcome this, we use MEP to quantify the depth-resolved structure of the particles and surrounding matrix. We identify several defect types within the particles, ranging from point defects to stacking faults that are otherwise hidden in the Moiré pattern of conventional imaging. We also measure the strain and interfacial distortions accompanying the nanoparticles. Observations across multiple nanoparticles highlight the rich diversity of structural features present in this system, which can guide further simulation and engineering efforts. 

\end{abstract}

\maketitle

\section{Introduction}

Nanoparticles embedded in a crystalline host have attracted attention for their mechanical \cite{Wei2004-im, Rzychon2014-rw, Kalchenko2021-lp, Heczko2017-ku}, optical \cite{Nie2018-en, Li2018-mr, Plakhotnik2018-ks}, electronic \cite{Suriyaprakash2017-uj, Minho2023-gg, Song2013-ff}, and magnetic \cite{Shalimov2009-ag, Song2013-ff} properties, which strongly differ from the bulk. For example,  silicon carbide nanoparticles \cite{Castelletto2014-jq} embedded in a Si matrix have been proposed as a platform to host spin qubits \cite{Zhu2025-it}. The large lattice mismatch between the particle and host (19.7\%) induces structural distortion and defect formation \cite{Wang2019-cn}. Because quantum functionality depends on the nature of spin defects \cite{Zhu2025-it, Anderson2019-xd} and their local environments \cite{Ivady2019-yi}, a comprehensive structural understanding of these systems is required.

Achieving this understanding requires tools that offer high-spatial-resolution structural and compositional mapping \cite{Jagadeesh2023-mq, Stefanos2018-fl, Awasthi2024-rz}. Scanning transmission and parallel-beam transmission electron microscopy (S/TEM) remain the primary methods for directly characterizing these systems. Where matrix and nanoparticle crystals overlap, however, Moiré patterns are often observed \cite{Hirsch1993-iy, Bassett1958-jk, Khurana2022-hk}. Because the lattice mismatch and relative rotation angle determine the resulting Moiré periodicity and contrast, the patterns can be difficult to interpret \cite{Kim2015-qp}. Conventional S/TEM imaging is also predominantly sensitive to structures near the probe focal plane because its depth of field is limited \cite{Borisevich2006-db, Cosgriff2007-mi}. It therefore resolves three-dimensional (3D) structural variation poorly. This limitation becomes particularly severe when nanoparticles are randomly distributed along the electron beam direction, where projection effects can obscure their structural signatures and often produce weak or ambiguous Moiré contrast. Despite significant advances in S/TEM-based analysis of nanostructures, Moiré contrast from buried nanostructures still cannot be reliably traced back to the atomic configuration that produces it.

Electron ptychography offers a route to overcome both limitations, unraveling Moire patterns and separating the nanoparticles in 3D. Rather than forming an image directly, it reconstructs the complex specimen transmission function from a 4D-STEM dataset of overlapping diffraction patterns. Iterative multislice ptychography implementations solve for a stack of slices through the specimen, so they intrinsically account for dynamical scattering in the object reconstructions \cite{Chen2021-ep}. Depth information then comes from the reconstruction itself rather than from the probe depth of field, so structures that overlap in projection can be separated slice by slice.

In this study, we demonstrate that multislice electron ptychography (MEP) measures the depth-resolved structural features of embedded nanoparticles and the matrix distortions they induce. We use SOI containing embedded SiC nanoparticles as a model system due to its technological relevance. The light-element sensitivity of ptychography, in addition to its lateral and depth resolution, is key to measuring the complete structure. We show, through combined experiment and simulation, that the limited depth of field in conventional STEM leads to a loss of embedded structural information, particularly for nanoparticles located away from the probe focal plane. Using MEP, we resolve the 3D position of the SiC nanoparticles directly, along with their stacking order, point defects, and inversion domain boundaries, all critical to quantum functionality. In addition, combining reconstructed columns with non-rigid registration reveals the three-dimensional strain distribution in the surrounding Si matrix. These capabilities establish MEP as a powerful approach for decoding Moirés in complex, buried nanostructures. The resulting depth-resolved structural information can guide the rational design and engineering of quantum materials and nanoscale devices.

\section{Results and Discussion}

\subsection{Elusive embedded SiC nanoparticles in conventional STEM imaging}

\begin{figure*}[h]
    \centering
    \includegraphics[width=\textwidth]{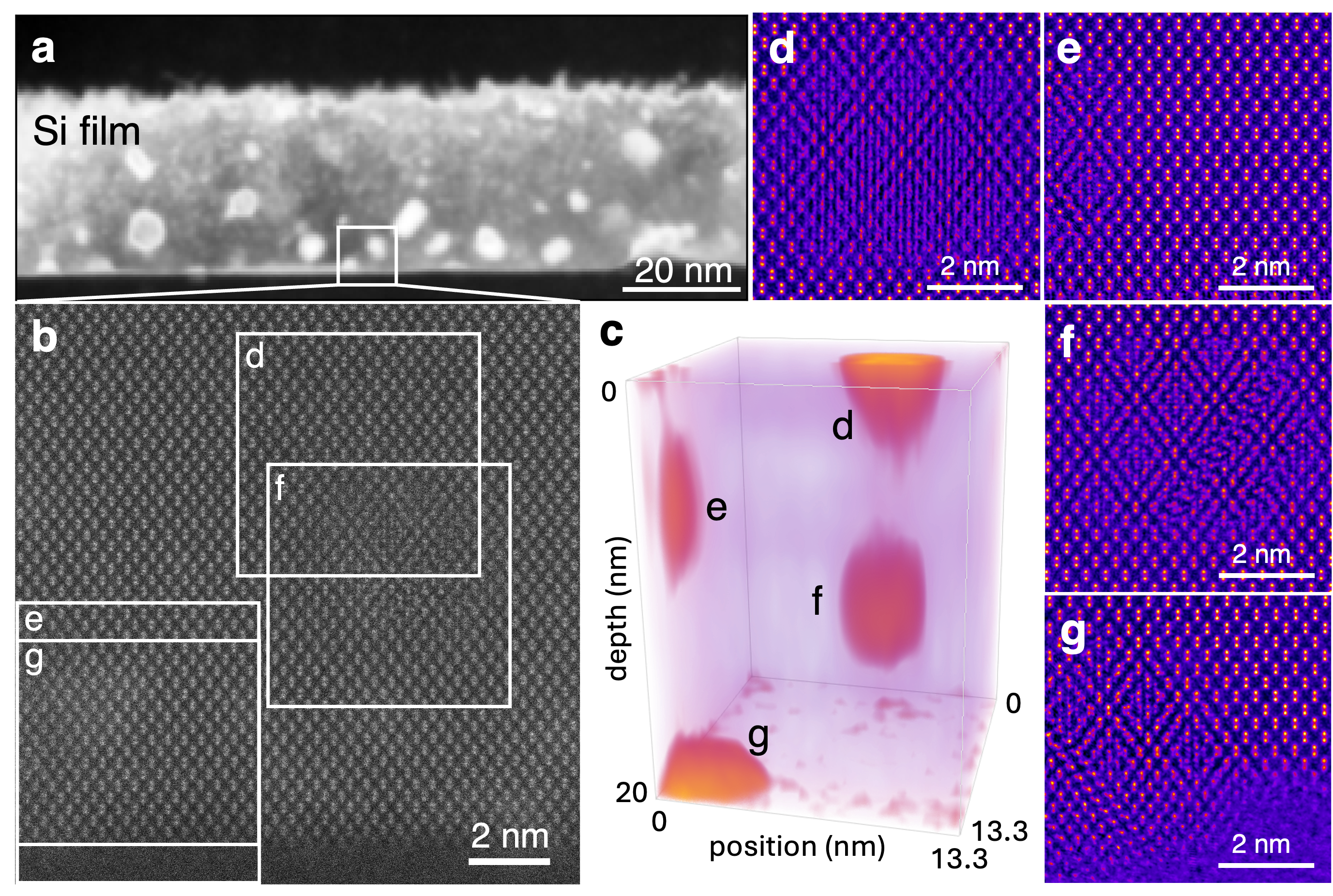}
    \caption{(a) Inverted virtual bright-field (BF) image reconstructed from an NBD 4D-STEM dataset, revealing the distribution of SiC nanoparticles within the Si layer. (b) Experimental on-focus HAADF-STEM image acquired from the region marked in (a). (c) 3D MEP visualization of four SiC nanoparticles located at different depths within the Si matrix. (d)-(g) Representative MEP slices through the nanoparticles labeled in (b), revealing their local lattice and stacking structures. }
    \label{fig:1}
\end{figure*}

An inverted virtual bright-field image from a nanobeam diffraction (NBD) 4D-STEM dataset yields the spatial distribution of nanoparticles embedded within the SOI layer, with a pronounced accumulation near the Si/\ch{SiO2} interface (Figure \ref{fig:1}a and Figure S1). In the image, the nanoparticles appear as bright features. Electron energy-loss spectroscopy (EELS) further indicates that carbon is predominantly at the nanoparticle positions (Figure S2). In addition, the Si L$_{2,3}$-edge fine structure acquired from the particles exhibits a sharp feature at approximately 105 eV, consistent with that of SiC \cite{Zhou2012-on}.

Although the NBD dataset readily detects nanoparticles, projection strongly suppresses detailed structural information. This is because the nanoparticles can occupy different positions in 3D, including along the electron-beam direction, which in turn affects their visibility in the Si matrix. The limits of depth resolution and projection extend to conventional real-space STEM imaging as well, where SiC nanoparticles show substantial particle-to-particle variation in visibility with some remaining nearly indistinguishable from the surrounding Si matrix. A representative region, marked by the white box in Figure \ref{fig:1}a, is examined by atomic-resolution HAADF-STEM (Figure \ref{fig:1}b), where the image is dominated by the projected Si lattice and displays Moiré contrast as a faint signature of the embedded nanoparticles. To explore this further, we used multislice STEM image simulations, combined with Fourier transform (FT) spatial frequency analysis, to understand the SiC contribution to the images (Figures S3 and S4, Methods and Supplementary Note 1). Specifically, when a nanoparticle is positioned near the entrance surface, the HAADF-STEM image exhibits pronounced Moiré contrast and measurable SiC-related spatial frequencies (Figure S3). As the nanoparticle is placed progressively deeper within the Si matrix, both the real-space Moiré contrast and the ratio of SiC/Si spatial frequency amplitudes decrease rapidly, even though the nanoparticle structure is identical. 

While integrated differential phase-contrast STEM (iDPC-STEM) is sensitive to subtle variations in projected electrostatic potential \cite{Lazic2016-ei},  simulations show that these images contain the same depth-dependent suppression as HAADF and fail to resolve the distinct SiC lattice when the nanoparticle is deep within the sample (Figure S4). Under otherwise identical imaging conditions, nanoparticle depth alone is therefore sufficient to obscure the structural signature of an embedded SiC nanoparticle. The thickness-dependent simulations further show that increasing the thickness of the surrounding Si matrix suppresses the SiC-related signal, producing substantially lower FT peak-amplitude ratios even when the nanoparticle lies near the focal plane (Figures S3 and S4, gray to black lines). Thus, the simulations demonstrate that conventional projection imaging can conceal the atomic structural information of a crystalline inclusion, including its polytype and possible defect configurations. Recovering the internal structure and defect landscape of these inclusions, therefore, requires depth-resolved information.

To disentangle the SiC nanoparticle structures from the surrounding Si matrix, we apply MEP to a volume of 3,538 nm$^3$ (13.3 nm $\times$ 13.3 nm $\times$ 20 nm) from the same region shown in Figure \ref{fig:1}b. The MEP reconstruction (Figure \ref{fig:1}c-g), reveals that this region actually contains four nanoparticles, rather than the two that appear in the conventional image. A 3D visualization of four distinct SiC nanoparticles located at different depths is shown in Figure \ref{fig:1}c. Cutouts around the nanoparticles taken from representative slices of the reconstruction are provided in Figure \ref{fig:1}d-g, highlighting their individual atomic structures resolved in depth.

The nanoparticle in Figure \ref{fig:1}d,  located near the entrance surface, is resolved more clearly than in the HAADF image (Figure \ref{fig:1}b) where it produced weak but discernible Moiré contrast. Additionally, the more deeply buried nanoparticles in Figure \ref{fig:1}e-g are all clearly distinguished in their respective slices. In each case, the depth-resolved MEP slices reveal the structure of each embedded nanoparticle, including pronounced contrast and resolved Si-C column pairs. The stacking sequence in some particles also appears to deviate from 3C-SiC. Thus, MEP can recover the atomic structure and defects of these otherwise concealed crystalline inclusions and distinguish particles that would otherwise overlap in conventional S/TEM.

\subsection{Recovering the atomic structure of the buried SiC nanoparticles}

\begin{figure}[h]
    \centering
    \includegraphics[width=3.1in]{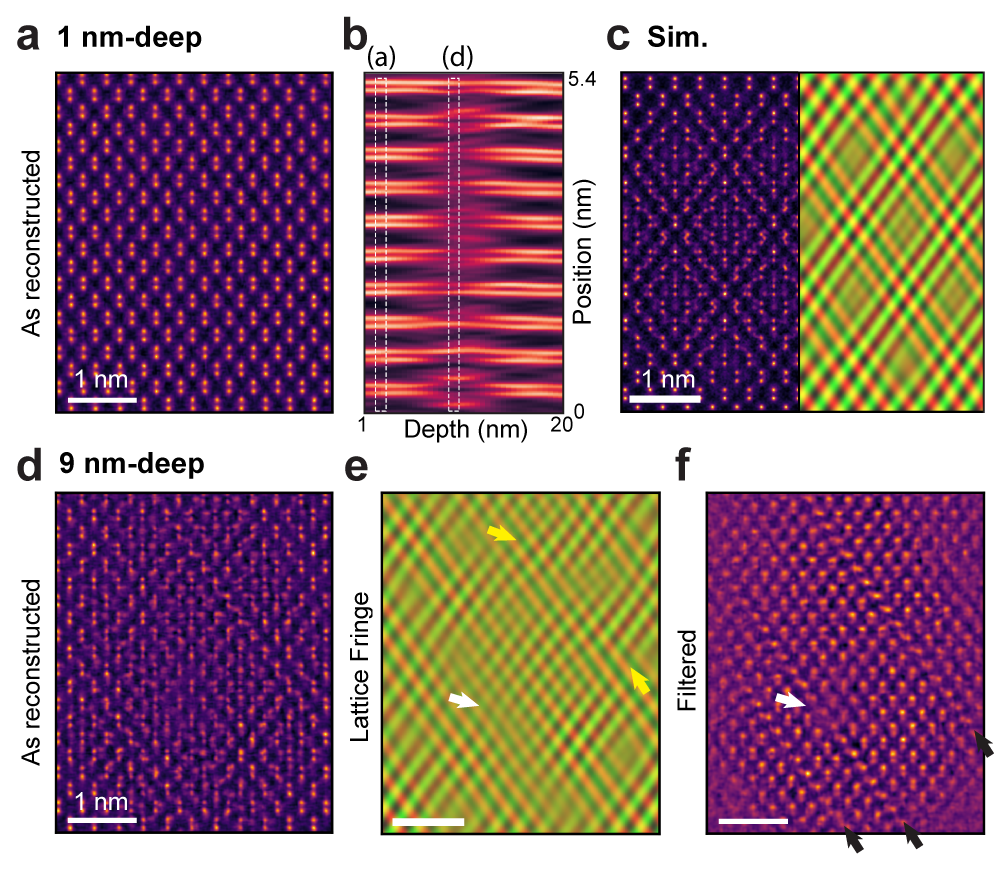}
    \caption{(a) Reconstructed MEP slice near the entrance surface, approximately 1 nm below the top surface, showing resolved Si dumbbells. (b) Depth-dependent phase map extracted along the \hkl[001]$_\textrm{Si}$ direction. Dashed boxes indicate the depths of the slices shown in (a) and (d). (c) Simulated MEP slice of a 3C-SiC nanoparticle embedded in a Si matrix, together with the corresponding color-coded lattice fringes extracted by Fourier filtering selected spatial frequencies associated with \hkl{1-11}$_\textrm{Si}$ and the\hkl{1-11}$_\textrm{3C-SiC}$. (d) Experimental MEP slice acquired at a depth of approximately 9 nm, showing contrast from the embedded SiC/Si heterostructure. (e) Fourier-filtered lattice fringes extracted from (d) using the \hkl{1-11} reflections of Si and 3C-SiC. Yellow arrows indicate distortions and discontinuous stacking and the white arrow points to weakened contrast. (f) Fourier-filtered image obtained after suppressing the dominant Si lattice contribution in (d). Black arrows indicate the stacking faults within the SiC nanoparticle, and the white arrow marks the possible vacancy cluster.}
    \label{fig:2}
\end{figure}

Next, depth-resolved MEP is used to capture the structures of buried SiC nanoparticles, comparing reconstructed slices above and within the particle depth range. Figure \ref{fig:2}a shows an MEP slice near the entrance surface, where only the Si dumbbell structure is resolved. Figure \ref {fig:2}b shows a depth-dependent phase map extracted along the \hkl[001]$_\textrm{Si}$ direction. Near the entrance and exit surfaces, the phase map is dominated by the Si dumbbell structure. By contrast, slices at depths of approximately 7--10 nm exhibit additional modulation superimposed on the Si lattice, indicating contributions from a buried SiC nanoparticle.

The depth profile in Figure \ref{fig:2}b also shows that the projected potential associated with the Si matrix extends into the depth range occupied by the nanoparticle. The Si and SiC contributions are therefore not completely isolated within individual MEP slices. Instead, their overlap produces contrast that retains information about the local atomic arrangement of the embedded SiC crystal. To interpret this contrast, we reconstruct a simulated 4D STEM dataset containing a 3C-SiC nanoparticle embedded in a Si matrix using MEP. The structural configuration of the particle is the same as in Figures S3 and S4 with \hkl[001]$_\textrm{3C-SiC}$ aligned parallel to \hkl[001]$_\textrm{Si}$. The MEP reconstructed slice from simulations reproduces the contrast seen in experiment (Figure \ref{fig:2}c). Color-coded lattice fringes were obtained by Fourier filtering selected \hkl{1-11} spatial frequencies of the Si and 3C-SiC lattices. The green and red fringes correspond to the Friedel pairs associated with the \hkl(-111) and \hkl(1-11) reflections, respectively. The resulting fringes remain straight and continuous across the nanoparticle region, as expected from the periodic overlap of an ordered SiC inclusion with the surrounding Si matrix.

Figure \ref{fig:2}d shows an  MEP slice from experiment at a depth of 9 nm, where the additional phase modulation identified in Figure \ref{fig:2}b is pronounced. The slice displays contrast from the embedded SiC/Si heterostructure. Unlike the simulated result, however, the lattice fringes in experiment are not spatially uniform. The fringes extracted from the \hkl{1-11}$_\textrm{Si,3C-SiC}$ peak family contain locally distorted, discontinuous, and weakened regions, as indicated by yellow and white arrows in Figure \ref{fig:2}e. These deviations indicate that the buried nanoparticle does not consist of a perfectly periodic SiC lattice, but instead contains local disorder and aperiodic structural features.

The discontinuous and weakened fringes, however, provide useful initial evidence for local structural heterogeneity. But, the correspondence between a defect and its Moiré signature is not unique. The appearance of the fringes depends not only on defect type, but also on defect position, spatial extent, orientation, and overlap with the surrounding Si lattice \cite{Fitzgerald1966-on, Bassett1958-jk}. Consequently, different atomic configurations may produce similar Moiré perturbations, whereas some defects may generate only weak or ambiguous changes. Moiré contrast can therefore indicate the presence and approximate location of structural disorder, but it cannot by itself determine the underlying atomic configuration (Figure S5). Recovering that configuration requires separating the SiC contribution from the overlapping Si lattice within the reconstruction.

Further analysis is enabled by the thermal-vibration-limited lateral resolution of MEP \cite{Chen2021-ep} that resolves individual atomic columns of both lattices. As highlighted in Figure \ref{fig:2}d, the reconstructed slices are the superposition of the Si and SiC structures that can be separated via Fourier filtering, as described in Supplementary Note 2. The result is shown in Figure \ref{fig:2}f, where the separated particle reveals a predominantly 3C-SiC structure with distinct Si and C atomic columns. Notably, comparable features are not seen in reconstructed slices above the nanoparticle (Figure S5 and Supplementary Note 2), supporting their assignment to the embedded inclusion rather than to Fourier-filtering artifacts.

Several stacking faults are also directly resolved within the buried SiC nanoparticle, as indicated by the black arrows in Figure \ref{fig:2}f. Distorted and discontinuous fringes marked by yellow arrows in Figure \ref{fig:2}e lie along one such stacking fault, linking the breakdown of fringe periodicity to local stacking disorder. Similarly, a possible vacancy cluster within the nanoparticle produces locally weakened contrast, as indicated by the white arrows in Figure \ref{fig:2}e-f. The remaining stacking faults (dashed black arrows in Figure \ref{fig:2}f), however, produce less distinct perturbations in the fringe pattern, suggesting that their contributions depend on their depth and overlap geometry. Fourier filtering of depth-resolved MEP slices nonetheless recovers these defects and allows direct identification of their atomic configurations. These resolved defects provide the basis for examining how embedded SiC nanoparticles accommodate interfacial mismatch through defects, as discussed in the following sections.

\subsection{Atomic structure of nanoparticles}

\begin{figure}[h]
    \centering
    \includegraphics[width=3.1in]{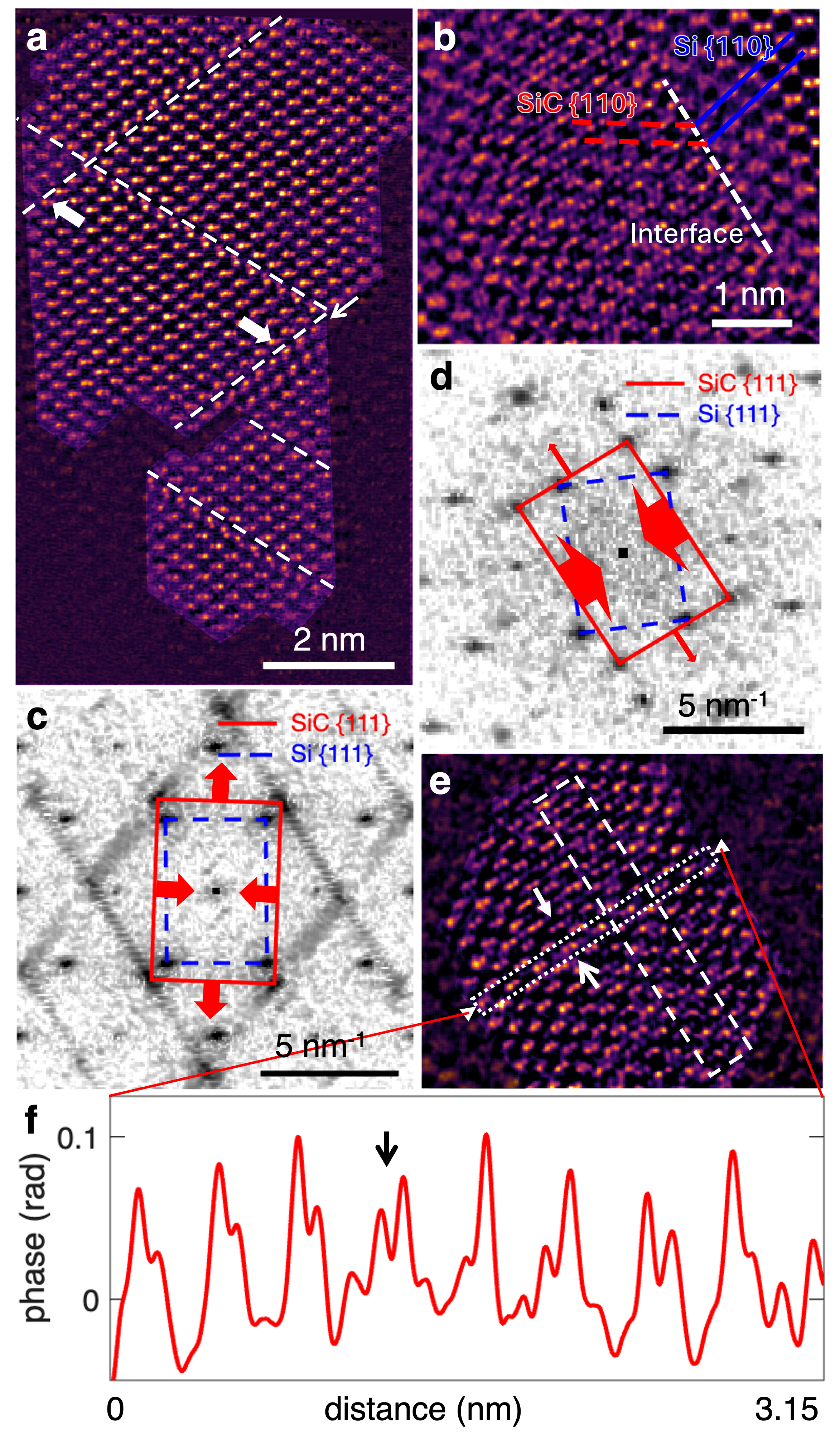}
    \caption{(a) Fourier-separated structure of a large composite nanoparticle with extended defects along the dashed lines, separating inverted domains indicated by arrows. (b) Reconstructed slice of a smaller nanoparticle showing the Si and SiC lattices and matched plane spacings along the interface. Fourier transforms of the (c) larger and (d) smaller nanoparticles with SiC and Si \hkl{111} reflections bounded by rectangles and arrows indicating compressive or tensile strains along \hkl[110] and \hkl[001]. (e) A smaller nanoparticle with a disordered region at the core, enclosed by a dashed rectangle. The dotted rectangle indicates the region corresponding to the line profile. The unfilled arrow indicates an antisite defect in the line profile and the solid arrow indicates a vacancy in neighboring atom columns. (f) A line profile showing phase variations and antisite defects in the nanoparticle.}
    \label{fig:Inside}
\end{figure}

Regardless of particle depth, Fourier-filtered MEP slices resolve features of the embedded nanoparticles that conventional imaging cannot, including particle morphology, crystallographic orientation relative to the matrix, internal strain, and point/extended defects. Each feature influences quantum behavior at its own length scale, from nanoscale morphology down to atomic-scale defects. Morphology varies considerably across the film. Larger particles (above $\sim$5 nm in diameter), such as the one in Figure \ref{fig:Inside}a, are composed of several subdomains, whereas smaller particles (below $\sim$5 nm), such as the one in Figure \ref{fig:Inside}b, are single crystalline. 

The large lattice mismatch between SiC and Si (19.7\%) can be accommodated by strain and defects introduced during nucleation or growth. The nanoparticles can also partially accommodate this mismatch by rotating relative to the matrix, and Fourier transforms of nanoparticle-containing slices reveal that the two particles in Figure \ref{fig:Inside}a,b do so to different degrees. In the larger nanoparticle (Figure \ref{fig:Inside}a), the SiC \hkl{111} planes are rotated by only 2.7\textdegree{} to align with a pair of Si \hkl{111} planes (Figure \ref{fig:Inside}c). The smaller nanoparticle (Figure \ref{fig:Inside}b) is instead rotated by 24.3\textdegree{}, such that its SiC \hkl{111} reflections are collinear with a pair of Si \hkl{111} reflections (Figure \ref{fig:Inside}d).

The 24.3\textdegree{} rotation of the smaller nanoparticle matches the corresponding plane spacings along its longer interface with the matrix, producing a faceted, elongated particle. Such shapes are consistent with growth rates that depend on interface coherence, since incoherent interfaces migrate faster than coherent ones owing to their higher interfacial energy and mobility \cite{Porter2021-ao}, leaving the lattice-matched facets as the slow-growing long sides. In contrast, a small rotation of the larger particle distributes the lattice mismatch more evenly across directions. Without lattice-matched facets to slow its growth, the particle can grow faster and larger.

We compute average strains within each nanoparticle from plane spacings in Fourier transforms of the slices, with the pixel size calibrated to the Si \hkl{111} reflections assuming a relaxed matrix away from the nanoparticles. Both nanoparticles show tensile strain along \hkl[001] and compressive strain along \hkl[110] (arrows in Figure \ref{fig:Inside}c,d). The larger nanoparticle is strained nearly isotropically in magnitude, at 1\% and $-1$\%, respectively. The smaller nanoparticle is strained more strongly and anisotropically in magnitude, at 4\% and $-0.2$\%, consistent with its larger mismatch along \hkl[001] and matched planes along \hkl[110]. The smaller particle thus accommodates mismatch largely through strain, whereas the larger particle relies on extended defects and subdomains, consistent with the orientation-dependent growth described above.

Lattice mismatch also leaves signatures at finer length scales. In the smaller nanoparticle, the Fourier-separated reconstruction shows individual Si and C columns (Figure \ref{fig:Inside}e), with reduced contrast in a disordered core (dashed rectangle). Nearby, antisites and vacancies reduce or reverse the column contrast, respectively (arrows in Figure \ref{fig:Inside}e and line profile in Figure \ref{fig:Inside}f).

\begin{figure}[h]
    \centering
    \includegraphics[width=3.1in]{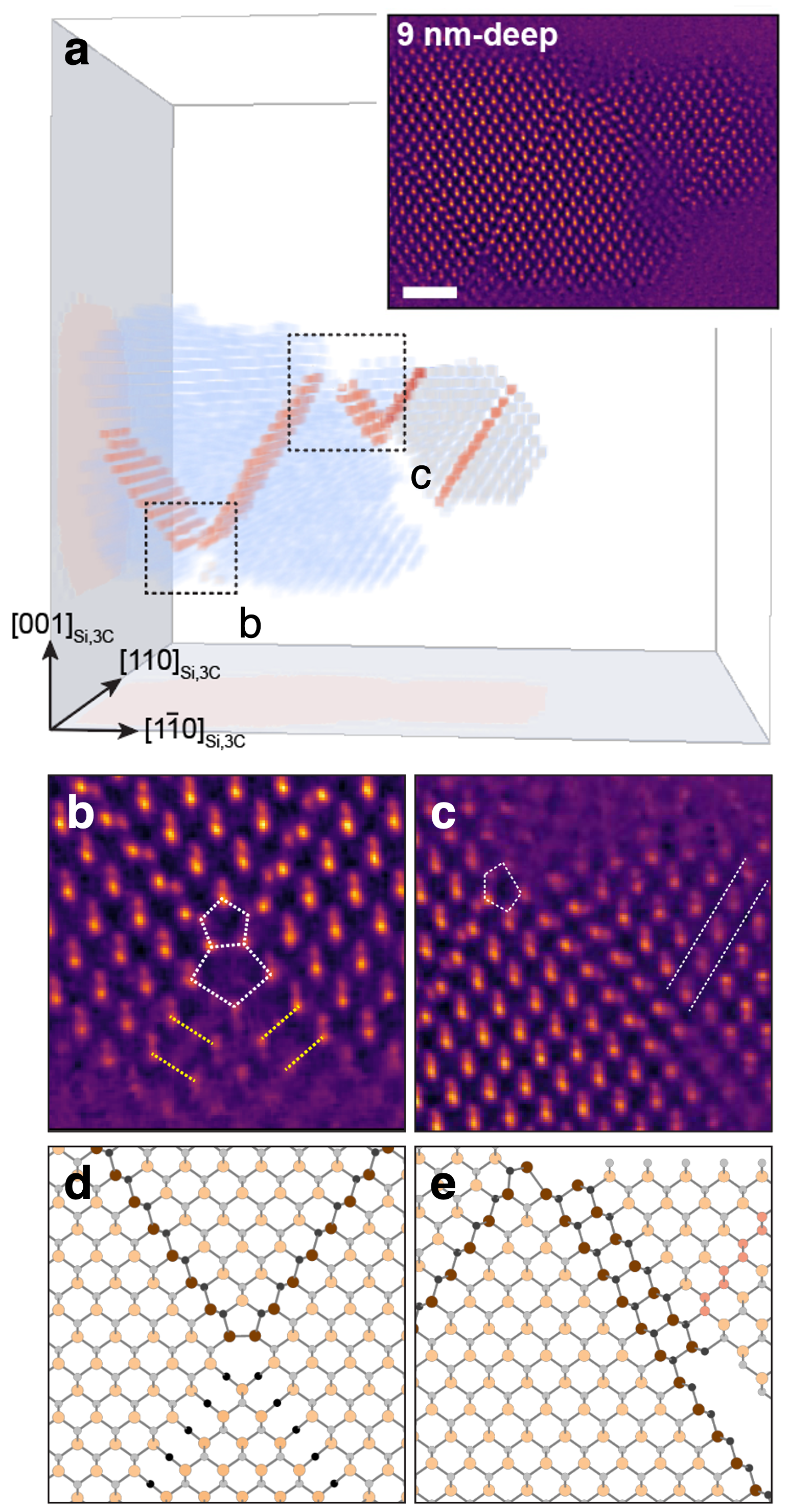}
    \caption{(a) A 3D representation of the Fourier-filtered SiC structure, with extended defects highlighted in red, and with an inset around a particle in the  9 nm deep slice along the beam direction. (b) and (c) Cropped regions at the intersection of extended defects Fourier-filtered with bond distortions and Si-C inversions marked with polygons and dashed lines, accompanied by (d) and (e) schematic atomic structures in these regions.}
    \label{fig:Defects}
\end{figure}

Larger nanoparticles instead contain extended defects and subdomains. The nanoparticle in Figure \ref{fig:Defects} comprises two merged sub-particles. The larger contains three subdomains separated by stacking faults, and the smaller contains a single stacking fault. Such stacking disorder is well known in bulk SiC \cite{Feng2023-ps, Sun2012-ya, Jacobson2004-rm} and thin films \cite{Kim2026-qv}. The subdomains in the larger particle share the same lattice orientation and differ at most in polarity, suggesting growth from a single nucleus rather than coalescence. Inversion domain boundaries (yellow lines) appear at some sub-particle and subdomain interfaces, accompanied by bond distortions that form rings of varying sizes. Stacking faults can enhance color center coherence and emissivity \cite{Lee2021-pq}, but when accompanied by broken bonds, as here, these properties may degrade \cite{Zhu2023-jg, Nagura2026-sd, Viglione2026-ma}. Although a single reconstruction cannot establish causality, these relations between particle size, orientation, and defect type are otherwise inaccessible.

MEP therefore reveals the interplay between nanoparticle morphology, crystallographic rotation, defects, and strain, all of which shape quantum properties but are obscured in conventional imaging by Moiré patterns. Point defects may introduce unintended color centers \cite{Lee2021-me, Zhang2023-ub, Kobayashi2019-hf, Bernardini2004-xg}, disorder may degrade the emission and coherence of targeted ones \cite{Hallen2016-fo, He2018-xe, Xi2015-ms, Heera1996-du}, and strain alters both the local band structure and defect energy levels \cite{Tissot2024-qd, Hu2025-rw, Dietz2022-us}. Similarly, interface crystallography dictates bonding between the nanoparticles and matrix \cite{Onishi2025-bm, Nagura2026-sd}, which is crucial to their viability as color center hosts. These structural features also reveal how nanoparticle growth is coupled to crystallography, interfaces, and defects. Understanding these growth pathways could guide the tuning of nucleation conditions and heat treatments toward an optimal nanostructured state. Together, these structure-property and structure-processing insights provide new degrees of freedom to engineer color centers and their environments.

\subsection{Strains in the matrix around nanoparticles}

\begin{figure}[h]
    \centering
    \includegraphics[width=3.1in]{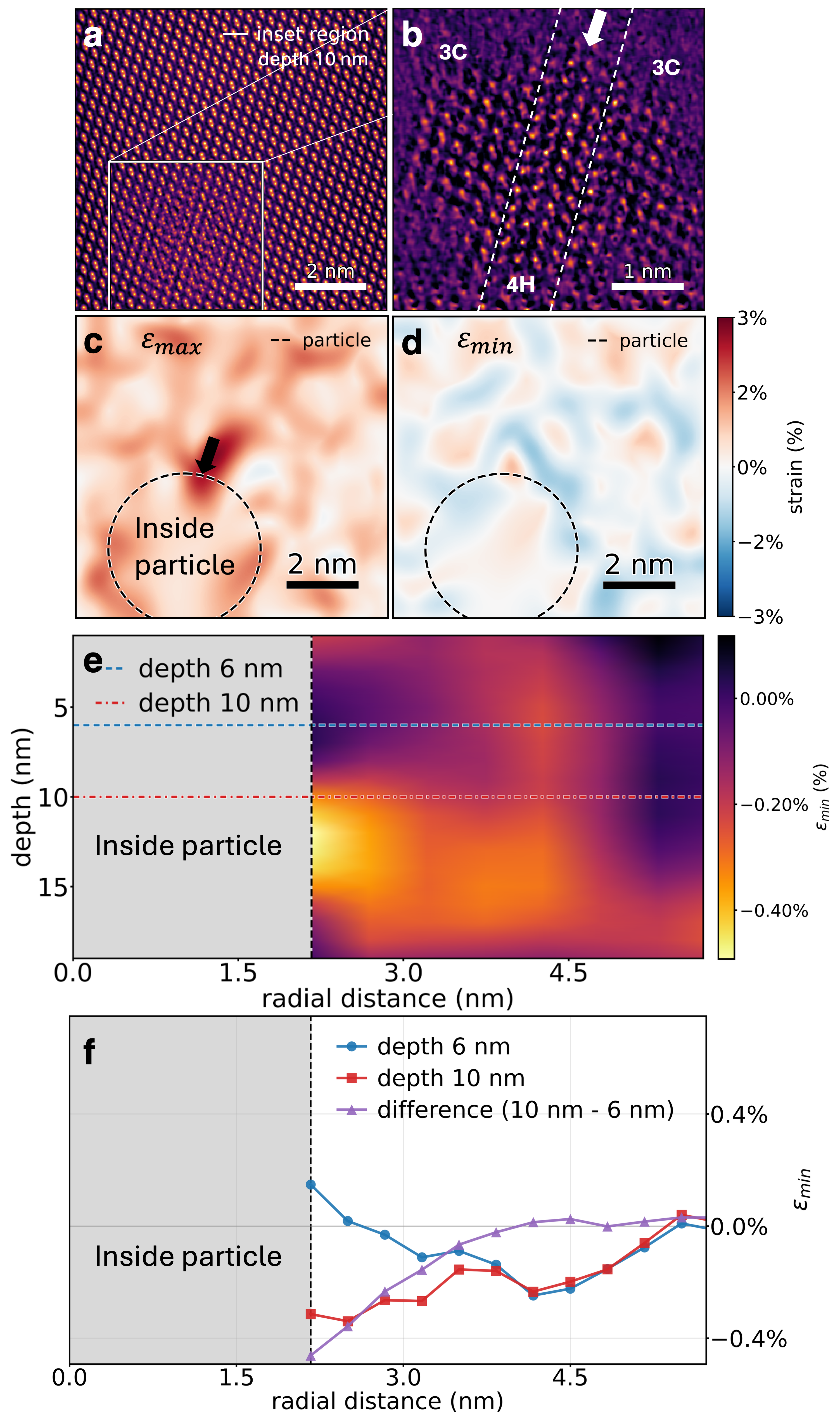}
\caption{(a) A slice 10 nm deep containing a small nanoparticle, with (b) an inset of the Fourier-separated SiC structure showing stacking disorder that produces 3C and 4H domains. (c) Maximum and (d) minimum principal strains in the particle-containing slice, with a dashed circle bounding the particle. The solid arrow in (c) marks a region of large local strain. (e) Radial principal strain as a function of radius and depth. (f) Decay of the radial principal strain away from the particle in slices with and without the particle, with inverse-power-law-plus-offset fits.}
    \label{fig:Outside}
\end{figure}

Beyond the nanoparticles themselves, the picometer-precise atom positions in MEP reconstructions reveal subtle distortions in the surrounding Si matrix. These strains influence interfacial properties and point-defect dynamics both inside and outside the nanoparticles \cite{Hu2025-rw, Udvarhelyi2018-sh}. With the Si matrix separated from the nanoparticles, we quantify strain slice by slice using non-rigid registration (NRR) with the \texttt{elastix} toolbox \cite{Klein2010-eo, Shamonin2013-sn}. For small nanoparticles, such as the one in Figure \ref{fig:Outside}, individual slices contain the entire particle and measure the strain around it. Simulated nanoparticle-containing structures with and without strains demonstrate strain recovery with a root mean square (RMS) error below 0.1\%. While experimental datasets, which are typically noisier, show more local variations in strain, global trends arising from accumulated displacements are expected to be more robust.

Figure \ref{fig:Outside}c,d shows the principal strains in a particle-containing slice. Locating the particle center from a kernel density estimate of the Fourier-filtered structure shows that the principal strain directions align with the radial and azimuthal directions. The two strains have opposite signs, averaging $-0.1$\% (radial) and 1\% (azimuthal) in the particle-containing slice, and reaching $-0.5$\% and 1.1\% at the particle boundary. Although not monotonic, they decay to 0\% and 0.8\%, respectively, 6 nm from the particle. Across depth, the magnitude of the radial strain increases locally around the nanoparticle and drops sharply toward the reference slice (Figure \ref{fig:Outside}e). The radial strain map in Figure \ref{fig:Outside}e further shows higher strains directly below the particle compared to above it. This is partly due to the global strain of the sample, which increases with depth and does not decay radially. But the difference in the radial strain above and below the nanoparticle also points to anisotropy, possibly arising from the crystallography of the nanoparticle relative to the matrix. These strain variations indicate that despite a largely incoherent interface, the particle is not fully relaxed, and that strains in the matrix may play a role in driving the crystallography and morphology of the nanoparticle during growth.

Away from the nanoparticle, strain arises mainly from global bending of the thin TEM sample during preparation, as shown by tilt variations in local position-averaged convergent beam electron diffraction (PACBED) patterns in Figure S5. This depth-dependent global strain of approximately 0.2\% is comparable to the local strains and is sufficient to conceal them in projection. Additionally, there is a smoothly varying strain away from the particle common to the two slices in Figure \ref{fig:Outside}f. Such a strain may be attributed to external sources, sample geometry and edge effects from the strain computation. Accounting for these by considering difference between the strains in the slices reveals a smoothly decaying strain originating at the nanoparticle surface. The radial decay is consistent with an inverse-power law, with an exponent of 2.3, close to the expected inverse-cube strains for inhomogeneities in linear elastic media \cite{Balluffi2012-cg, Douin2001-ye}, but noise in the strain maps limits quantitative verification.

In contrast, the azimuthal strain shows no clear intensification near the nanoparticle beyond a general increasing trend. Simulations show a similar deviation from the analytic strain (Figure S6), which arises from compression of the transmission function within slices rather than from noise or systematic error (see Methods). Nonetheless, a region of high strain appears near the particle (arrow in Figure \ref{fig:Outside}c), adjacent to a stacking fault that meets intersecting surface facets inside the nanoparticle. This strain decays with depth toward the reference slice and can therefore be attributed to the nanoparticle structure. Such localized strain at stacking faults and interfacial boundaries is lost in projected Moiré patterns and points to structural evolution during synthesis that idealized models do not capture.

\section{Conclusion}

MEP resolves the atomic structure of both embedded nanoparticles and their crystalline host, recovering information that conventional imaging cannot access. For SiC nanoparticles in an SOI film, Fourier separation of the overlapping lattices reveals stacking faults, inversion domains, point defects, and disorder within the particles. These features, together with particle rotation and internal strain, accommodate the lattice mismatch with the matrix in a size-dependent manner. Smaller particles rotate to match lattice planes along their interfaces and accommodate the remaining mismatch largely through strain, whereas larger particles contain extended defects and subdomains. Non-rigid registration further reveals the strain these particles impose on the surrounding matrix, slice by slice. These structural insights can inform studies of the mechanical, electronic, and optical properties of nanostructured materials, as well as their fabrication.

\section{Materials and Methods}

\subsection{Thin film preparation}

Samples used commercially available p-type SOI substrates from Soitec ([boron] = 1\texttimes 10\textsuperscript{15} cm\textsuperscript{-3}), with a 205 nm thick \hkl{100} oriented Si device layer and a 400 nm buried oxide layer. Subsequent carbon ion implantation of the SOI substrates at an elevated temperature of 500 °C used an ion energy of 100 keV and an implantation dose of 4.135\texttimes  10\textsuperscript{16} ions/cm\textsuperscript{2}. Finally, crystalline SiC nanoparticles are formed through thermal annealing at 1200 °C for 30 minutes.

\subsection{Multislice Simulations}

Atomic models of the Si/SiC heterostructure were built using Python-based code. STEM image simulations were performed for nanoparticles positioned at different depths within the Si matrix using a Python-based implementation of the multislice method under conditions matched to the experimental acquisition parameters, such as convergence semi-angle and detector collection angles. Thermal vibrations of the atoms were incorporated using the frozen-phonon approximation with an Einstein model, and 20 phonon configurations were used.

\subsection{Electron Microscopy}

As-received SOI samples, consisting of a Si film containing nanoparticles on a buried \ch{SiO2} layer over a Si substrate, were prepared in cross-section. The samples in Figures \ref{fig:Outside} and \ref{fig:Inside}a were prepared by mechanical wedge polishing followed by broad-beam Ar ion milling \cite{Voyles2003-uc}, whereas those in Figures \ref{fig:1}, \ref{fig:2}, and \ref{fig:Inside}b were prepared by focused ion beam (FIB) lift-out \cite{Giannuzzi2005-ds} on an FEI Helios Nanolab 600 DualBeam, followed by broad-beam Ar ion milling. All Ar ion milling was performed with a Fischione 1051 Ion Mill, starting at 2 kV and finishing at 0.5 kV.

STEM datasets were acquired on a Themis Z S/TEM operated at 200/300 kV. The ADF-STEM images, collected at 300 kV used a 25.0 mrad convergence semi-angle and a collection semi-angle range of 72--200 mrad. The nanobeam 4D-STEM dataset in Figure \ref{fig:1}, also acquired at 300 kV, used a 0.47 mrad convergence semi-angle and 256 $\times$ 100 probe positions with a scan step of 0.93 nm. The inverted virtual bright-field image was formed from a 2 mrad collection semi-angle centered on the bright-field disk. The 4D-STEM datasets for MEP were acquired using an EMPAD detector \cite{Tate2016-uu} with an overfocus of around 10 nm, a dwell time of 1 ms per probe position, and a beam current of 20 pA. Detailed acquisition parameters for each dataset are provided in Table S1.

\subsection{Multislice Ptychography Reconstructions}

Ptychographic reconstructions were performed using the Python-based \verb|phaser| package \cite{Gilgenbach2026-tm}, with a gradient descent engine \cite{Candes2015-jj,Gilgenbach2026-tm,Lee2025-cz} using the Adam optimizer for object and probe updates and stochastic gradient descent (SGD) for probe position updates. Reconstruction parameters were tuned empirically to optimize lateral and depth resolution and are listed for each dataset in Table S1. All diffraction patterns were padded to 192 $\times$ 192 pixels, giving sub-20 pm real-space pixel sizes while retaining efficient fast Fourier transforms.

\subsection{Strained embedded nanoparticle simulations}

Multislice 4D STEM simulations and subsequent ptychographic reconstructions were used to validate the recovery of nanoparticle structure and strain by MEP. A 5 nm diameter 3C-SiC nanoparticle was embedded in a 10 nm $\times$ 10 nm $\times$ 20 nm Si supercell by replacing Si with 3C-SiC within a sphere. Because the experimental interfaces vary considerably, the simulations used this simplified interface. To model strain, displacements decaying with the inverse square of distance from the interface were applied to the Si matrix, yielding strains that decay with the inverse cube, corresponding to an isotropic linear elastic spherical inclusion in an isotropic linear elastic matrix \cite{Douin2001-ye}. The particle itself was given a uniform strain, which NRR cannot recover without an unstrained reference. The radial matrix strain at the interface was set to 1\%, comparable to experiment. The structure was then Fourier-shifted within the supercell to place the particle asymmetrically and probe edge effects in the potential.

\subsection{Strain mapping by non-rigid registration}

Strains in the ptychographic reconstructions were extracted by NRR using the \texttt{elastix} Python toolbox \cite{Klein2010-eo, Shamonin2013-sn}, with near-surface slices well separated from the nanoparticle and its strain field used as the reference. Principal strains and their eigenvector angles were then computed in each slice to determine the radial and azimuthal components. The validity of NRR for MEP reconstructions, and the effect of finite depth resolution on strain recovery, were assessed using the simulated structures. For the undistorted structure, NRR strains were negligible, with an RMS value of 0.064\% and a maximum of 0.33\%. For the distorted structure, the inverse-cube radial strain field was recovered with an RMS error of 0.083\% relative to the simulation transmission functions (Figure S6). Larger deviations from the analytic strain arise from compression of the object transmission function into slices and are most pronounced for the azimuthal principal strain. Azimuthal strains measured from the ground-truth transmission functions, reduced to 1 nm slices, closely match those from the reconstructions despite both deviating from the analytic model. These deviations are therefore not reconstruction errors but require informed interpretation.

\begin{acknowledgments}

The authors acknowledge support from the Air Force Office of Scientific Research (FA9550-22-1-0370). The authors acknowledge the MIT SuperCloud and Lincoln Laboratory Supercomputing Center for providing HPC resources that have contributed to the research results reported in this paper. This material is based upon work supported by the U.S. Department of Energy, Office of Science, National Quantum Information Science Research Centers. Claude (Anthropic) was used to assist with data analysis code development, figure generation, and debugging during this work. All outputs were reviewed and verified by the authors, who take full responsibility for the content of this manuscript.

\end{acknowledgments}

\section*{Data Availability Statement}

The data that support the findings of this study are available from the corresponding author upon reasonable request.

\bibliography{paperpile}

\end{document}